\documentclass[runningheads]{llncs}
\usepackage[T1]{fontenc}
\usepackage{amsmath}                 % must precede newtxmath
\usepackage{newtxtext}
\usepackage[varvw]{newtxmath}        % Times Roman as basic font
\usepackage{bm}
\usepackage{graphicx}
\usepackage{booktabs}
\usepackage{microtype}
\usepackage{url}
\usepackage{color}

\newcommand{\ii}{\mathrm{i}}
\newcommand{\dd}{\,\mathrm{d}}
\newcommand{\avg}[1]{\overline{#1}}
\newcommand{\wh}[1]{\widehat{#1}}
\newcommand{\Renc}{R_{\mathrm{enc}}}
\newcommand{\sinc}{\operatorname{sinc}}
\newcommand{\QI}{\mathcal Q_I}

\begin{document}

\title{Finite-Transit Response of a Buoyant Plume to a Baroclinic Wave}
\titlerunning{Finite-Transit Plume Response to a Baroclinic Wave}

\author{Ayan Kumar Banerjee}
\authorrunning{A. K. Banerjee}

\institute{Amrita School of Artificial Intelligence,\\
Amrita Vishwa Vidyapeetham, Coimbatore, India\\
\email{ak\_banerjee@cb.amrita.edu}}

\maketitle

\begingroup
\renewcommand{\thefootnote}{}
\footnotetext{\textit{Note:} This article has been submitted to 6th International Conference on Recent Advances in Mechanical Infrastructure (ICRAM 2027) and is under review. After it is published, it will be found in the Proceedings
lecture notes.\par
\smallskip
\textcopyright\ 2027 Ayan Kumar Banerjee. This article is
distributed under a Creative Commons Attribution-NonCommercial 4.0 International
(CC BY-NC) License. \url{https://creativecommons.org/licenses/by-nc/4.0/}}
\endgroup

\begin{abstract}
An ascending plume in a rotating baroclinic flow may develop a temperature pattern at the dominant wave mode, but the organization of its upward transport is less clear because plume width, rise speed and temperature can respond differently to the wave. This work develops a finite-transit response model and examines these contributions using nine previously reported simulations of a heated plume in an Ekman-free rotating annulus. The exact fixed-strip balances for temperature and volume flux simplify the equations, which relate the complex response to the wave forcing, the transit time and the frequency seen by the ascending fluid. The analysis of 27 field exports reveals different phase organization of temperature, volume flux and thermal transport. The highest flux-phase concentration is around 0.95, but another case with concentration 0.84 shows a sampled phase change close to $2\pi$, so concentration alone is not enough to guarantee locking.
\end{abstract}

% ---------- 1 ----------
\section{Introduction and Research Motivation}

In a rotating baroclinic flow, localized heating produces a rising plume embedded in a larger-scale circulation. Rotating-annulus convection with localized and bidirectional thermal forcing has been studied experimentally, numerically and by stability and reduced-order analysis \cite{r3,r4,r5,r7,r8,r9,r10,r12,r13,r15,r16}, and the dynamics of forced plumes in stratified surroundings are a closely related problem \cite{r14}. When the circulation supports a baroclinic wave, the plume can develop a repeated pattern along the wave direction. Its connection with the transport of fluid and heat is less clear: a warm region may become more prominent either because the plume occupies a larger fraction of the observation strip, because the fluid rises faster, or because its temperature excess grows, and these changes need not be in phase. Classical integral plume theory \cite{r1} describes the mean ascent of a plume through an entrainment law. In an unsteady plume, however, the velocity, buoyancy and cross-sectional shape evolve simultaneously \cite{r6}. The role of low-level convergence associated with large-scale waves in organising convection has been recognised in earlier studies. Similarly, the adjustment of a fast response to a slower oscillation through one-way forcing is a well-established feature of forced synchronisation. The challenge, therefore, lies in developing a quantitative understanding of how individual plume quantities respond to the large-scale oscillation while accounting for the finite time taken by the fluid to ascend.

The simulations of Swarnakar et al.\ \cite{r2} present a suitable setting: a narrow heated inlet close to the outer bottom of a rotating rectangular annulus with a cooled inner wall and free-slip boundaries, which eliminate the Ekman layers. The objectives here are to determine (i) how a prescribed baroclinic wave affects plume temperature, signed volume flux and thermal transport during a finite ascent, so that the pattern locking can be understood as a purely kinematic consequence of advection through the wave field, and (ii) which features of this response can be assessed from the available simulation fields. The wave mode and frequency are prescribed inputs; wave selection, a mutual synchronisation threshold and feedback upon the wave are not considered.

% ---------- 2 ----------
\section{Wave-Forced Organization and Response Model}

\paragraph{Geometry and observables.} Let $s=y$ be the periodic coordinate, $x$ the transverse coordinate and $z$ height, with velocity $\bm u=(u,v,w)$. The rectangular channel (transverse extent 0.075--0.195~m, periodic length $L_c=0.80$~m, baroclinic height $H=0.30$~m, damping layer up to $z=0.50$~m) has a 5~mm inlet strip at the outer bottom injecting $(u,v,w)=(0,0,w_0)$ at 307~K, an inner wall at 287~K and $Pr=1$; the other impermeable boundaries are free-slip, and $z=H$ is not a rigid lid \cite{r2}. Nine cases combine $w_0=0.0012$, $0.0060$ and $0.0120$~m/s ($Ri_0=99$, 4 and 1) with $\Omega=0.89$, 1.35 and 1.81~rad/s ($Ro=0.267$, 0.116 and 0.0646), labelled (a)--(i) with rotation increasing within each $Ri_0$ group. A coherent wave is written
\begin{gather}
 \bm u_w=\mathrm{Re}\{\wh{\bm u}^{\,w}_m(x,z)e^{\ii\phi}\},\quad
 \phi=k_ms-\omega_wt,\nonumber\\
 k_m=\frac{2\pi m}{L_c},\quad c=\frac{\omega_w}{k_m}.
 \label{eq:wave}
\end{gather}
Three observables are defined on a fixed strip $I=[x_a,x_w]$ of width $\ell_I$ at the heated outer wall, chosen independently of the instantaneous wave phase, with $\langle f\rangle_I=\ell_I^{-1}\int_I f\dd x$ and a fixed reference $T_r$:
\begin{gather}
 \QI=\int_I w\dd x,\quad P=\langle T-T_r\rangle_I,\nonumber\\
 J=\langle w(T-T_r)\rangle_I .
 \label{eq:obs}
\end{gather}
The flux $\QI$ is defined to retain both upward and downward contributions, as excluding instantaneous downflow alters its conservation law and modal content. A change in the reference temperature $T_r$ by $\Delta T_r$ modifies $J$ by $-\Delta T_r\QI/\ell_I$. It is therefore necessary to maintain the same reference temperature throughout the analysis. The flux through the fixed strip $\QI$, the flux associated with the moving idealized core $Q_c=bW_c$, and that estimated from the positive mean upflow coincide only when the core is fully contained within the strip and contributions from the surrounding flow are negligible.

\paragraph{Exact temperature and volume constraints.} In an incompressible plume, convergence modifies the plume shape and spatial extent. This redistributes the scalar field through advection, without directly increasing the scalar concentration within a fluid parcel.
With $\partial_tT+\nabla\!\cdot(\bm uT)=\kappa_T\nabla^2T$ and $\nabla\!\cdot\bm u=0$, the fixed-strip thermal and volume budgets are exact:
\begin{equation}
 \begin{split}
 \partial_t\langle T\rangle_I+\partial_s\langle vT\rangle_I+\partial_z\langle wT\rangle_I
 &=\kappa_T(\partial_s^2+\partial_z^2)\langle T\rangle_I\\
 &\quad-\frac{[uT-\kappa_T\partial_xT]_{x_a}^{x_w}}{\ell_I},
 \end{split}
 \label{eq:stripheat}
\end{equation}
\begin{equation}
 \partial_z\QI+\partial_s\mathcal V_I=u_a,
 \label{eq:fixedvolume}
\end{equation}
where $\mathcal V_I=\int_Iv\dd x$ and $u_a=u(x_a,s,z,t)$. There is no storage term in \eqref{eq:fixedvolume} because the strip volume is fixed. For $\theta=T-\avg T$ the coherent component obeys
\begin{equation}
 \begin{split}
 \left[\avg u\partial_x+\avg w\partial_z-\kappa_T(\partial_x^2+\partial_z^2-k_m^2)-\ii(\omega_w-k_m\avg v)\right]\wh\theta_m\\
 \qquad=-\wh u_m\partial_x\avg T-\wh w_m\partial_z\avg T+\wh r_m,
 \end{split}
 \label{eq:fullthermal}
\end{equation}
where $\wh r_m$ represents coherent nonlinear interactions, and its neglect constitutes a linear-response approximation that can be tested. These identities describe the different pathways contributing to the flux but do not establish the underlying causal mechanism. Since both $u_a$ and $\mathcal V_I$ may include inflow induced by the plume itself, their correlation with $\QI$ alone is insufficient to establish one-way forcing.

\paragraph{Thermal response along the ascent.} For a coherent ascending core with mean drift $U(z)$ and rise speed $W(z)>0$, neglecting vertical diffusion on the response scale gives
\begin{align}
 [\partial_t+U\partial_s+W\partial_z+\gamma_p-K_s\partial_s^2]\,p&=\mathrm{Re}\{S_T(z)e^{\ii\phi}\},\nonumber\\
 S_T&=-\langle\wh u^{\,w}_m\partial_x\avg T+\wh w^{\,w}_m\partial_z\avg T\rangle_I ,
 \label{eq:thermalreduction}
\end{align}
with $p=P-\avg P$, exchange rate $\gamma_p\ge0$ and along-circuit mixing $K_s\ge0$, both supplied independently of the response being tested. Writing $p=\mathrm{Re}\{\wh p_m(z)e^{\ii\phi}\}$,
\begin{gather}
 W\frac{\dd\wh p_m}{\dd z}+(\sigma_T-\ii\nu)\,\wh p_m=S_T,\nonumber\\
 \sigma_T=\gamma_p+K_sk_m^2,\quad \nu=\omega_w-k_mU.
 \label{eq:thermalode}
\end{gather}
The phase accumulated by the rising fluid is governed by the encounter frequency $\nu$, rather than by the laboratory frequency alone. For a causal interpretation, the wave velocity in $S_T$ needs to be defined independently of the plume response. If the measured total coherent velocity is used instead, the resulting thermal response can only be interpreted as a conditional diagnostic.

\paragraph{Width, speed and exchange contributions to flux.} A slender top-hat plume core has width $b(s,z,t)$, rise speed $W_c$ and flux $Q_c=bW_c$, with interface balance
\begin{equation}
 \partial_tb+\partial_s(v_cb)+\partial_zQ_c=E-D,\quad D=\lambda Q_c,
 \label{eq:core}
\end{equation}
where $E,D$ are gross inward and outward volume exchange per unit height and circuit length. Linearizing about a steady $s$-uniform state with $\beta=b_1/\bar b$, $\eta=W_1/\bar W$, $q_c=Q_{c,1}/\bar Q_c=\beta+\eta$, $\gamma_E=\bar E/\bar b$ and $\mathcal D=\partial_t+\bar U\partial_s+\bar W\partial_z$ gives
\begin{equation}
\begin{aligned}
\mathcal Dq_c+\gamma_Eq_c
&=-\partial_sv_1+(\partial_t+\bar U\partial_s)\eta\\
&\quad+\frac{E_1}{\bar b}-\bar W\lambda_1 .
\end{aligned}
\end{equation}

The response driven solely by convergence is therefore valid only when variations in the core velocity and exchange are negligible. It represents a limiting case of the core budget rather than the exact fixed-strip identity. If $E=\alpha_EW_c$ and $E_1/\bar E=a_W\eta+a_b\beta$, where $a_W$ and $a_b$ are the logarithmic derivatives of $\alpha_E$, the corresponding harmonic form is given by
\begin{gather}
 \bar W\frac{\dd\wh q_c}{\dd z}+(\sigma_q-\ii\nu)\,\wh q_c=S_q,\nonumber\\
 \sigma_q=\gamma_E(1-a_b),\nonumber\\
 S_q=-\ii k_m\wh v_1+[\gamma_E(a_W-a_b)-\ii\nu]\wh\eta-\bar W\wh\lambda_1 .
 \label{eq:fluxode}
\end{gather}
In the rigid-rise limit ($\eta=0$), the flux response is driven by $-\partial_sv_1$ and damped at a rate $\gamma_E$. In the passive limit ($\eta=w_1/\bar W$), incompressibility instead yields $\mathcal D\beta+\gamma_E(1-a_b)\beta=\partial_xu_1+[\bar W'-\gamma_E(1-a_W)]\eta-\bar W\lambda_1$. In this case, along-circuit convergence acts through vertical stretching and does not necessarily lead to an increase in plume width. These two limiting cases are considered for illustration and do not establish bounds on the actual velocity response.

\begin{figure}
  \centering
  \includegraphics[width=\textwidth]{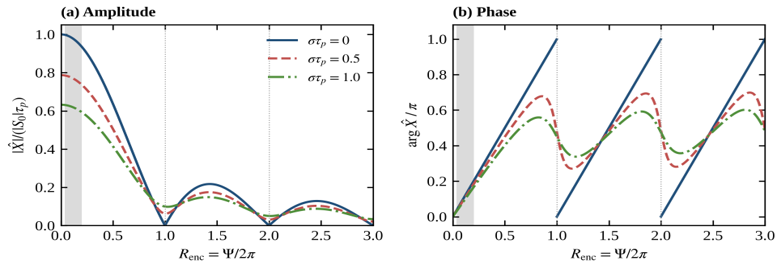}
  \caption{Amplitude (a) and phase (b) of the constant-forcing response for three damping levels $\sigma\tau_p$. The amplitude is normalised by $|S_0|\tau_p$. The grey band marks the range of the computed proxies $R_{\mathrm{enc},*}$ (0.037--0.201). Curves are analytical and not fitted to the simulations.}
  \label{fig:sinc}
\end{figure}

\paragraph{Finite-transit gain, phase and transit-time dispersion.} Both reduced responses have the form $W\wh X'+(\sigma_X-\ii\nu)\wh X=S_X$ with $X=p$ or $q_c$, whose solution is
\begin{align}
 \wh X(z_o)&=\wh X(z_0)\,G_X(z_0,z_o) +\int_{z_0}^{z_o}\frac{S_X(\zeta)}{W(\zeta)}G_X(\zeta,z_o)\dd\zeta,\label{eq:green}\\
 G_X(\zeta,z_o)&=\exp\!\left[-\int_\zeta^{z_o}\frac{\sigma_X-\ii\nu}{W}\dd z\right].\nonumber
\end{align}
The incoming anomaly at the matching plane $z_0$ must be measured or resolved; it vanishes at a uniform-temperature inlet only for a strip entirely within that inlet. The transit time and encounter phase are
\begin{gather}
 \tau_p=\int_{z_0}^{z_o}\frac{\dd z}{W},\nonumber\\
 \Psi=\int_{z_0}^{z_o}\frac{\omega_w-k_mU}{W}\dd z,\quad \Renc=\frac{\Psi}{2\pi}.
 \label{eq:transit}
\end{gather}
Cancellation depends on the complete weighted integral, including the phase of $S_X(z)$, not on an unweighted integral of convergence. For constant coefficients, constant forcing $S_0$ and zero incoming anomaly, $\wh X=S_0(1-e^{-a\tau_p})/a$ with $a=\sigma-\ii\nu$, and for $\sigma=0$
\begin{equation}
 \wh X=S_0\,\tau_p\,e^{\ii\pi\Renc}\,\sinc(\pi\Renc),\quad \sinc x=\frac{\sin x}{x}.
 \label{eq:sinc}
\end{equation}
The signed sinc factor changes phase across its nonzero integer zeros. Those zeros belong to uniform lossless forcing histories; damping and nonuniform histories generally remove or shift them (Fig.~\ref{fig:sinc}), so $|\Renc|=1$ is not a universal locking threshold. A nearly frozen encounter requires a small accumulated absolute phase, for example $\int|\nu|\dd z/W\ll1$, which is stronger than completing less than one encounter cycle. In the convergence-only model with nonnegative damping and zero incoming response,
\begin{equation}
 \begin{split}
 |\wh q_c(z_o)|&\le\int_{z_0}^{z_o}\frac{|\wh{\partial_sv_1}|}{W}\,e^{-\int_z^{z_o}\gamma_E/W\,\dd\xi}\dd z\\
 &\le\max|\wh{\partial_sv_1}|\,\tau_p ,
 \end{split}
 \label{eq:bound}
\end{equation}
which is altered by speed forcing, loss-rate modulation or negative $\sigma_q$.

For a normalized transit-time distribution $h(\tau)$ and common constant forcing, $\wh X_{\mathrm{eff}}=(S_0/a)[1-\mathcal L_h(a)]$ with $\mathcal L_h(a)=\int_0^\infty h(\tau)e^{-a\tau}\dd\tau$; for a gamma distribution with mean $\bar\tau$ and coefficient of variation $\delta$, $\mathcal L_h(a)=(1+a\bar\tau\delta^2)^{-1/\delta^2}$. At fixed $\bar\tau$ and $a\ne0$ with $\mathrm{Re}\,a\ge0$, $\delta\to\infty$ gives $\wh X_{\mathrm{eff}}\to0$, whereas at $a=0$ the response is $S_0\bar\tau$ for every $\delta$; the limits do not commute and no distribution-independent response floor follows.

\paragraph{Connecting the observables.} For a core wholly contained within the strip, $\QI\simeq bW_c$, $P\simeq b\Theta_c/\ell_I$ and $J\simeq bW_c\Theta_c/\ell_I$. With $\chi=\Theta_{c,1}/\bar\Theta_c$, $p_r=P_1/\bar P$ and $j_r=J_1/\bar J$, linear order gives $q_c=\beta+\eta$, $p_r=\beta+\chi$, $j_r=\beta+\eta+\chi$, so that
\begin{equation}
 \beta=p_r+q_c-j_r,\quad \eta=j_r-p_r,\quad \chi=j_r-q_c ,
 \label{eq:decomposition}
\end{equation}
which also applies to complex harmonic coefficients. Measurements of temperature and flux alone are insufficient to distinguish the three contributions. A small variation in the strip-averaged temperature does not necessarily imply an isothermal plume core. Hence, \eqref{eq:decomposition} can be given a physical interpretation only when the underlying assumptions regarding plume occupancy, profile shape and small-amplitude variations are justified. For a fixed linear operator that is uniform in $s$, forcing at $(m,\omega_w)$ produces a response at the same mode and frequency once the transients have decayed, with successive maxima propagating at speed $c$ and separated by a distance $L_c/m$. Since this behaviour is common to all the mechanisms discussed above, distinguishing between them requires a comparison of their predicted response amplitudes and phases.

\paragraph{Phase statistics.} Let $A_m(t)$ be a bulk-wave reference outside $I$ and $X_m(t)=2L_c^{-1}\int_0^{L_c}X(s,t)e^{-\ii k_ms}\dd s$. Define
\begin{gather}
 \Delta_{X,A}=\arg(X_mA_m^*),\quad
 R_{X,A}=\left|\langle e^{\ii\Delta_{X,A}}\rangle\right|,\nonumber\\
 \mathcal C^2_{X,A}=\frac{|\langle X_mA_m^*\rangle|^2}{\langle|X_m|^2\rangle\langle|A_m|^2\rangle}.
 \label{eq:phase}
\end{gather}
$\mathcal C^2$ is a zero-lag complex-modal coherence, not a frequency-resolved spectrum. $R$ measures concentration and is unchanged by a common permutation of paired snapshots; persistent one-way locking additionally requires a common frequency and no sustained unwrapped relative-phase drift. For example, a steady one-radian drift over the record still gives $R=\sin(1/2)/(1/2)=0.959$. An ordered record, phase-slip checks and adequate duration are therefore needed. The cross-channel regression $\Gamma_w(x)=\langle w_m(x,t)A_m^*(t)\rangle/\langle|A_m|^2\rangle$ locates coherent vertical motion; a near-wall peak supports a localized response but does not uniquely separate plume fluid from a coupled wave eigenfunction.

% ---------- 3 ----------
\section{Comparison with the Simulation Fields}

\paragraph{Data and conventions.} All 27 exports were reprocessed: nine mean arrays ($116\times51\times7$), nine flux arrays ($116\times51\times5$) and nine horizontal-plane files, on a uniform export grid with $\Delta x=2.40$~mm and $\Delta z\simeq4.35$~mm. The planes contain $X,Y,T,u,v,w$ at 121 snapshots; removing the duplicated periodic endpoint leaves 104 independent $s$ positions and 52 transverse positions at a nominal height $z_o=0.15$~m inferred from the file names. No time vector is included, so the physical sampling interval is unknown and time-dependent results use snapshot index; physical frequency and propagation direction are not inferred without an aliasing and time-base check. With $\alpha_T=2.07\times10^{-4}$~K$^{-1}$, the source Richardson numbers are $Ri_0=98.7$, 3.95 and 0.987 (labels 99, 4, 1 retained). The plume strip is $I=[0.185,0.195]$~m and the bulk reference band is $[0.105,0.165]$~m in every case; $T_r$ is the single space- and snapshot-mean temperature in that band. $A_m$ is the bulk-$u$ coefficient and $m$ maximizes its mean power over $m=1,\ldots,8$. This common definition prevents a change of observable from being mistaken for a regime change.

\paragraph{Mode content and phase concentration.} The selected mode is $m=2$ in (d) and (g), and $m=3$ elsewhere; in case (b) the leading mode carries only 0.303 of the bulk-$u$ power in modes 1--8, so the single-mode approximation is less compelling there. Phase samples are retained when both amplitudes exceed 0.1 of their own record rms; coherence uses the full record. Temperature, signed volume flux and thermal transport show different degrees of phase organization (Table~\ref{tab:phase}). Flux and thermal transport are strongly concentrated in cases (d), (e) and (g), with $R_{Q,A}$ up to 0.953. In case (f), however, temperature remains comparatively well organized ($R_{P,A}=0.781$) while the flux concentration falls to 0.118 and $\mathcal C^2_{Q,A}$ to 0.015: a clear thermal pattern can coexist with weak organization of signed upward transport. The weak-inlet case (a) also has nonzero concentration without the sustained columnar morphology of the stronger-inlet groups. A temperature pattern alone therefore does not identify coherent upward transport of plume material. In the two stronger-inlet groups the relative flux amplitude $A_Q$ spans 0.387--1.205 whereas $A_P$ spans only 0.109--0.192, so flux modulation is not small and the linear core-flux equation requires its residual to be measured. Changing the amplitude threshold from 0 to 0.2~rms alters the concentrations by at most 0.043, whereas strip widths of 5--15~mm change $R_{Q,A}$ from 0.118 to 0.442 in case (f) and from 0.280 to 0.737 in (h), but only from 0.952 to 0.960 in (d); these are sensitivity ranges, not confidence intervals.

\begin{table}
  \centering\footnotesize
  \caption{Modal amplitudes and phase statistics for the common 10~mm strip ($\Omega$ in rad/s). $A_Q$ and $A_P$ are rms complex modal amplitudes divided by the magnitudes of the respective strip means; $R$ is the phase concentration and $\mathcal C^2$ the complex coherence relative to the bulk reference. Phase statistics are descriptive; they do not assign a persistent-locking regime.}
  \label{tab:phase}
  \setlength{\tabcolsep}{3.5pt}
  \begin{tabular}{@{}lrrrrrrrrr@{}}
    \toprule
    \textbf{\emph{Case}} & \textbf{\emph{Ri}$_0$} & \boldmath$\Omega$ & \textbf{\emph{m}} & \boldmath$A_Q$ & \boldmath$A_P$ & \boldmath$R_{P,A}$ & \boldmath$R_{Q,A}$ & \boldmath$R_{J,A}$ & \boldmath$\mathcal C^2_{Q,A}$ \\
    \midrule
    (a) & 99 & 0.89 & 3 & 1.151 & 0.231 & 0.777 & 0.628 & 0.623 & 0.422 \\
    (b) & 99 & 1.35 & 3 & 1.501 & 0.143 & 0.560 & 0.095 & 0.083 & 0.035 \\
    (c) & 99 & 1.81 & 3 & 1.451 & 0.186 & 0.562 & 0.269 & 0.296 & 0.077 \\
    (d) & 4  & 0.89 & 2 & 1.205 & 0.186 & 0.879 & 0.953 & 0.949 & 0.848 \\
    (e) & 4  & 1.35 & 3 & 0.804 & 0.170 & 0.823 & 0.809 & 0.775 & 0.621 \\
    (f) & 4  & 1.81 & 3 & 0.663 & 0.192 & 0.781 & 0.118 & 0.180 & 0.015 \\
    (g) & 1  & 0.89 & 2 & 0.492 & 0.147 & 0.847 & 0.836 & 0.872 & 0.665 \\
    (h) & 1  & 1.35 & 3 & 0.387 & 0.130 & 0.723 & 0.420 & 0.493 & 0.167 \\
    (i) & 1  & 1.81 & 3 & 0.455 & 0.109 & 0.573 & 0.285 & 0.314 & 0.098 \\
    \bottomrule
  \end{tabular}
\end{table}

\paragraph{Ordered phase records.} Phase unwrapping is performed only over consecutive snapshots that satisfy the amplitude criterion, preserving the stored snapshot order without connecting segments separated by rejected samples. A high degree of phase concentration does not necessarily imply persistent phase locking. Assuming the order is chronological, case (d) has a sampled flux-phase range of 1.64~rad but an end-to-end change of only 0.063~rad, and the longest valid segment in case (e), of 98 samples, changes by $-0.65$~rad, although appreciable excursions remain; both are candidates for phase entrainment rather than a common classification of all columnar cases. Case (g), with $R_{Q,A}=0.836$, nevertheless shows a sampled phase change of 6.21~rad, close to $2\pi$, mainly during an early excursion, which is a candidate phase slip rather than uninterrupted locking. Case (f) changes by 21.19~rad. Physical slip rates can only be estimated once the chronological order of the snapshots and the sampling interval are confirmed. The possibility of unresolved changes between consecutive snapshots cannot be ruled out. Cross-channel regressions reveal stronger coherent vertical motion near the heated wall in several columnar cases, suggesting a localized response. However, the presence of a node, a phase jump, or an amplitude peak alone is insufficient to establish the origin of the plume fluid. Similarly, the local phase relationship between flux and convergence does not clarify whether the observed response arises from external forcing or plume-induced inflow.

\paragraph{Transit estimates.} The mean moments, with $Q=\int\avg w\dd x$, $M=\int\avg w^{2}\dd x$ and $W_*=M/Q$, give the segment proxies
\begin{gather}
 U_*=\frac{\int\avg w\avg v\dd x}{Q},\quad \tau_*=\int_{0.02}^{0.15}\frac{\dd z}{W_*},\nonumber\\
 R_{\mathrm{enc},*}=\frac1{2\pi}\int_{0.02}^{0.15}\frac{k_m(c-U_*)}{W_*}\dd z .
\end{gather}
These distributions do not represent particle travel times and exclude the segment between the source and 2~cm. In Table~\ref{tab:transit}, the published phase-speed magnitudes are used to evaluate both directions of propagation, with the laboratory ratio defined as $R_{\mathrm{lab},*}=m|c|\tau_*/L_c$.

\begin{table}
  \centering\small
  \caption{Conditional mean-profile proxies over 0.02--0.15~m. Superscripts specify $c=+|c|$ or $c=-|c|$; they are alternatives pending a confirmed physical time base and propagation convention.}
  \label{tab:transit}
  \setlength{\tabcolsep}{9pt}
  \begin{tabular}{@{}crrrr@{}}
    \toprule
    Case & $\tau_*$ (s) & $R_{\mathrm{lab},*}$ & $R^{(+)}_{\mathrm{enc},*}$ & $R^{(-)}_{\mathrm{enc},*}$\\
    \midrule
    (d) & 8.84  & 0.057 & 0.151 & 0.037 \\
    (e) & 9.39  & 0.013 & 0.142 & 0.117 \\
    (f) & 10.44 & 0.021 & 0.167 & 0.125 \\
    (g) & 5.93  & 0.077 & 0.201 & 0.047 \\
    (h) & 6.11  & 0.034 & 0.163 & 0.094 \\
    (i) & 6.52  & 0.017 & 0.135 & 0.100 \\
    \bottomrule
  \end{tabular}
\end{table}

The principal Fourier phases advance with increasing snapshot index. Provided that the snapshots are chronologically ordered and free from temporal aliasing, this indicates wave propagation in the $-s$ direction in \eqref{eq:wave}. The negative-$c$ branch then gives $R_{\mathrm{enc},*}=0.037$--0.125, while the other branch gives 0.135--0.201, with transit times $\tau_*=5.9$--10.4~s. Neither branch approaches the nonzero integer cancellation points of the lossless model (Fig.~\ref{fig:sinc}), but a sub-period transit alone does not fix the response amplitude or establish a frozen encounter. A quantitative test of the mechanism requires the complex forcing and response at several heights, the matching-plane anomaly, a verified time base and independently estimated exchange and mixing, with temperature, signed flux and thermal transport predicted separately and no coefficient adjustment on held-out cases. A suitable error for each observable is
\begin{equation}
 \epsilon_X^2=\frac{\sum_j|\wh X^{\mathrm{obs}}_{m,j}-\wh X^{\mathrm{pred}}_{m,j}|^2}{\sum_j|\wh X^{\mathrm{obs}}_{m,j}|^2},
 \label{eq:error}
\end{equation}
where $j$ denotes the nonzero responses at different heights across the held-out cases. The amplitude error, phase error and phase persistence should be reported separately.

% ---------- 4 ----------
\section{Conclusions}

A finite-transit description of the plume response to a prescribed baroclinic wave has been developed from exact fixed-strip and moving-core balances, and both reduced equations have a Green-function solution governed by the encounter frequency along the ascent. Pattern locking at the wave mode can thus arise naturally from advection through the wave field without requiring dynamical feedback. However, the amplitude and phase of the response are governed by the transit time, damping and forcing history, rather than by a universal threshold. Reanalysis of the nine simulations reveals considerable differences in the phase organization of temperature, signed volume flux and thermal transport. As observed in case (g), a high degree of phase concentration does not necessarily imply sustained phase locking. The present analysis is limited by uncertainty in the physical time interval between horizontal snapshots, the availability of response data at only one nominal height, and the absence of native near-wall flow fields. Further work will focus on quantifying phase persistence in physical time and constructing phase-conditioned cross-channel composites using the available data. Passive tracer studies and controlled perturbations will also be undertaken to investigate the transport of fluid from the source and the potential feedback of the plume on the wave dynamics.

% ---------- references ----------

\end{document}